\documentclass[aps,twocolumn]{revtex4}
\usepackage{graphicx}

\begin{document}
\title{Microscopic {\em vs.} semi-microscopic models of the bosonic bath}
\author{Andrey R. Kolovsky}
\affiliation{Kirensky Institute of Physics, 660036, Krasnoyarsk, Russia} 
\affiliation{Siberian Federal University, 660041 Krasnoyarsk, Russia} 
\date{\today}

\begin{abstract}
We consider the fully microscopic model of the bosonic bath, which is given by the $M$-site  Bose-Hubbard model in the chaotic regime, and the semi-microscopic model of the bath, which is given by the set of $M$ damped and driven quantum linear oscillators. It is shown that in the stationary regime these baths are dual to each other, i.e., have the same autocorrelation function and spectral densities, and ensure the same dynamics for a small probe system attached to each bath.
\end{abstract}
\maketitle

\vspace{2cm}
\section{Introduction}
The thermal bath is the key notion in classical and quantum thermodynamics (statistical mechanics). It is an experimentally well-established result that, if we bring some system in contact with a thermal bath, the former relaxes to the steady state determined by the temperature and chemical potential of the bath. However, the formal proof of this result is a hard theoretical problem because one needs a microscopic model for the bath. One of these models is the celebrated Caldeira-Leggett model,  where the bath is mimicked by an infinite set of linear oscillators with all possible frequencies \cite{Cald81,Ditt98}. We notice that the requirement of infiniteness is crucial for this model because it ensures a continuous spectral density of the bath.

Besides the  Caldeira-Leggett model, one finds in the physical literature bath models with a finite number of degrees of freedom \cite{25,Cass09,Polk11,Borg16,105}. Here the crucial point is the chaotic dynamics of the system, which naturally ensures continuous spectral density. The famous example is the $M$-site Bose-Hubbard (BH) model, which is known to be a chaotic system from the viewpoints of both classical (positive Lyapunov exponents) and quantum (Wigner-Dyson statistics of the energy spectrum) chaos \cite{66,103,Paus21}. Because of this, the BH system provides a nice (i.e., relatively simple from the numerical viewpoint) model for a reservoir of Bose particles, which possesses all necessary properties of the thermal bath \cite{108,117,137}. 

Unfortunately, unlike the case of the Caldeira-Leggett model, the chaotic nature of the system hinders analytical studies of problems where the bosonic bath is given by the BH model. A way around this obstacle is suggested by the semi-microscopic model of the thermal bath \cite{Ajis12,123}, which will be discussed in some detail in Sec.~\ref{sec3} of the present work. The main difference between the microscopic and semi-microscopic models is that the former relaxes to the thermal state on its own, while for the latter model this relaxation is enforced by including specific Lindblad operators in the governing evolution equation. Because these Lindblad operators have a quadratic form in terms of the creation and annihilation operators, this opens the door for analytical studies. 

It is the primary aim of this work to relate the semi-microscopic model of the bosonic bath and the fully microscopic bosonic bath  given by the BH model to each other. As a side result, we also determine the value of the relaxation constant entering the Lindblad operators, which is the adjustable parameter in the semi-microscopic model. 

  
\section{Bose-Hubbard bath}\label{sec2}
We begin by discussing the BH model from the viewpoint of the thermalization problem.  In the Bloch basis, the system Hamiltonian reads
\begin{eqnarray}\label{BH}
\widehat{\cal H}= -J\sum_{k=1}^M \cos\left(\frac{2\pi k}{L}\right)\hat{b}^\dagger_k\hat{b}_k  \\
\nonumber
+ \frac{U}{2L}\sum_{k_1,k_2,k_3,k_4=1}^M   
\hat{b}^\dagger_{k_1}\hat{b}^\dagger_{k_2}\hat{b}_{k_3}\hat{b}_{k_4}\delta(k_1+k_2-k_3-k_4)  \;, 
\end{eqnarray}
where operators $\hat{b}_k$ and  $\hat{b}_k^\dagger$ annihilate/create the particle in the extended Bloch state with the quasimomentum $\kappa=2\pi k/M$, or, in the Wannier basis
\begin{equation}
\widehat{\cal H}=  -\frac{J}{2} \sum_{\ell=1}^{M-1} \left( \hat{a}^\dag_{\ell+1}\hat{a}_\ell +h.c.\right) 
  +\frac{U}{2}\sum_{\ell=1}^M \hat{n}_\ell(\hat{n}_\ell-1) \;, 
\end{equation}
where operators  $\hat{a}_\ell =M^{-1/2}\sum_k \hat{b}_k\exp(i2\pi k \ell/M)$ and $\hat{a}_\ell^\dagger$ annihilate/create the particle in the localized Wannier state. Parameters of the model are the hopping matrix element $J$ (which we set to unity in our numerical simulations), the microscopic interaction constant $U$, and the particle number $N$ or the particle density $\bar{n}=N/M$. The parameters $U$ and $\bar{n}$ determine the so-called macroscopic interaction constant $g=U\bar{n}$, which appears in the mean-field and pseudo-classical approaches to the BH model.

As was mentioned in the Introduction, with an increase in the inter-particle interaction strength $U$, the BH model exhibits a transition to chaos, where it can be used as a bosonic bath.  On the formal level, this means that for a wide subclass of initial states (which will be specified later on) the chaotic unitary evolution of the many-body density matrix $\widehat{\cal R} (t)$,
\begin{equation}\label{unitary}
\frac{d \widehat{\cal R}}{d t}=-i[ \widehat{\cal H}, \widehat{\cal R}] \;,
\end{equation}
leads to relaxation of the single-particle density matrix (SPDM) $\hat{\rho}(t)$,
\begin{equation}\label{spdm_qu}
\rho_{k,k'}(t)= {\rm Tr}[\hat{b}_k^\dagger \hat{b}_{k'}\widehat{\cal R}(t)] \;, 
\end{equation}
to the Bose-Einstein distribution \cite{137}. In other words, in the course of time the matrix $\hat{\rho}(t)$ approaches the diagonal matrix with diagonal matrix elements given by
\begin{equation}\label{BE}
\bar{n}_k =\frac{1}{e^{\beta(E_k-\mu)}-1}  \;, \quad E_k= -J\cos\left(\frac{2\pi k}{L}\right) \;,
\end{equation}
where the inverse temperature $\beta$ and the chemical potential $\mu$ are uniquely determined by the mean kinetic energy of the system per particle and the mean particle density $\bar{n}$ \cite{remark1}.

A remark on the thermalization rate $\gamma$ (i.e., the rate of the SPDM relaxation to the thermal state) is in order. In what follows, we use the following definition of $\gamma$. Consider the BH system in the thermal state with a given $\beta$ and $\mu$ and assume that we slightly perturb this state,  for example, by abruptly changing parameters of the model.  Then the system comes back to the thermal state (generally, with slightly different values of $\beta$ and $\mu$) during the characteristic time $\tau_{th}\sim1/\gamma$. We stress that one should distinguish between the thermalization and equilibration times. The latter term is reserved for the characteristic time during which the two BH systems with different chemical potentials or temperatures come to the same thermal state after being brought into contact. Needless to say, this time depends on the way of coupling and the system size \cite{preprint}. Unlike the equilibration time, the thermalization time is independent of $M$. It is the most important characteristic of the chaotic bosonic bath. In particular, it determines the decay of the bath correlation functions $C(\tau;t)$,
\begin{equation}\label{corr_qu}
C(\tau;t)={\rm Tr}[\hat{A}^\dagger\hat{A}(\tau) \widehat{\cal R}(t)] \;,\quad 
\end{equation}
where  $\hat{A}$ is some operator (for example, the operator $\hat{a}_\ell$) and $\hat{A}(\tau)=\exp(i\widehat{\cal H}\tau) \hat{A} \exp(-i\widehat{\cal H}\tau)$. 

\section{Pseudo-classical analysis}\label{sec3}
\begin{figure}
\centering
\includegraphics[width=8.5cm]{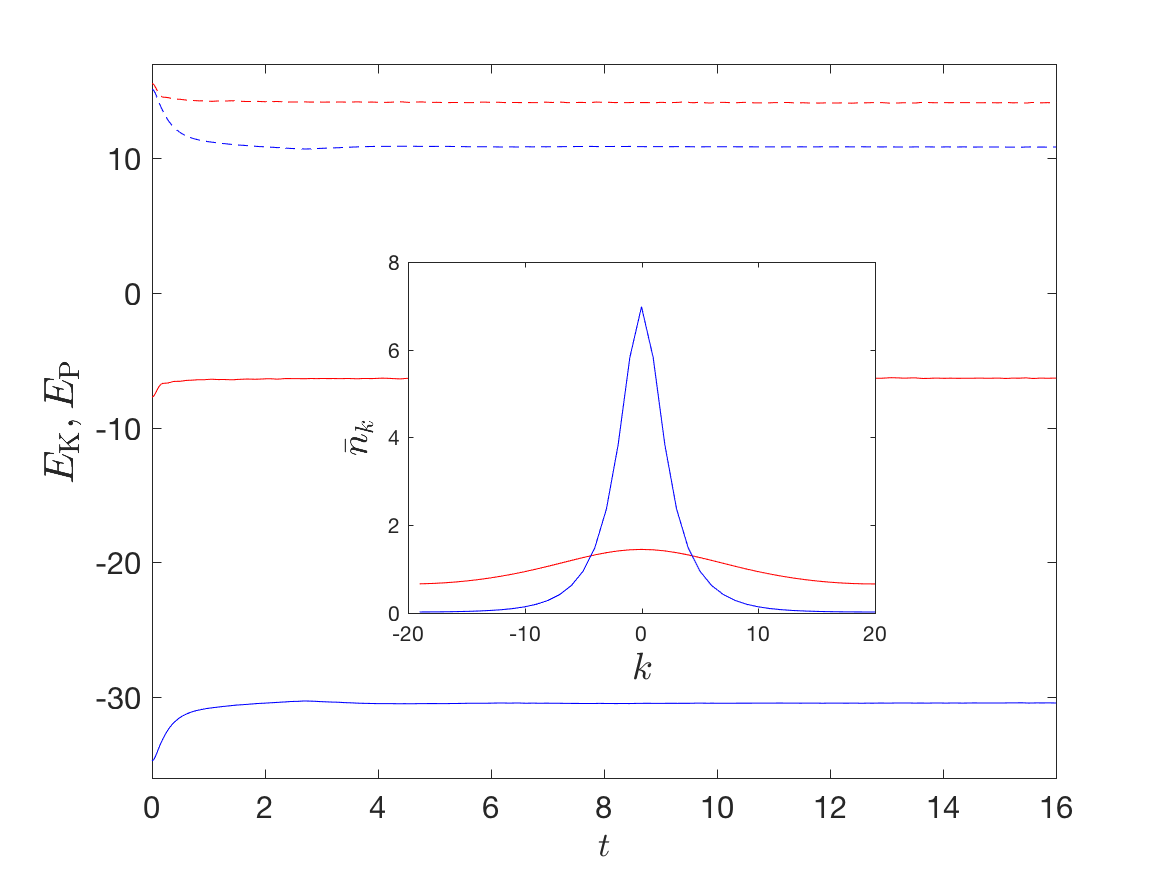}
\caption{Inset: Bose-Einstein distributions of non-interacting bosons in a lattice for $\beta=0.2$ and $\bar{n}=1$ ($\mu=-3.6125$), red line, and $\beta=2$ and $\bar{n}=1$ ($\mu=-1.0669$), blue line. The main panel shows dynamics of the kinetic (solid lines) and potential (dashed lines) energies of the BH system after quenching the interaction constant to the value $U=0.4$. The system size is $M=40$.}
\label{fig0}
\end{figure}

In this section we illustrate statements of Sec.~\ref{sec2} by considering the particular case where the initial density matrix $\widehat{\cal R}(t=0)$ is given by the thermal state for non-interacting bosons. To be certain we choose $\bar{n}=N/M=1$ and $\beta=0.2$ (hot bosons) and $\beta=2$ (cold bosons). Bose-Einstein distributions for the chosen values of the temperature are depicted in the inset in Fig.~\ref{fig0}. 

To have the possibility to address large BH systems, we resort to the pseudo-classical approach \cite{116,137}. Within this approximation, in the governing equation for the Husimi function  (which is uniquely determined by the many-body density matrix $\widehat{\cal R}(t)$ and is a function of $M$ complex variables $b_k$ and time) one neglects the terms proportional to $1/\bar{n}$. This converts the quantum equation of motion Eq.~(\ref{unitary}) into the classical Liouville equation. Furthermore, since in terms of the Husimi function the operation of taking the trace corresponds to integration over the classical phase space, we can estimate an arbitrary quantum-mechanical average by simply evolving classical trajectories in time and then averaging the result over the ensemble of initial conditions which samples the Husimi function at $t=0$. In particular, elements of the SPDM are found as 
\begin{equation}\label{spdm_cl}
\rho_{k,k'}(t)=\langle b^*_k(t) b_k(t) \rangle \;, \quad i\dot{b}_k=\frac{\partial H}{\partial b^*_k} \;,
\end{equation}
where
\begin{eqnarray}\label{BH_cl}
H= -J\sum_{k=1}^M \cos\left(\frac{2\pi k}{L}\right){b}^*_k{b}_k  \\
\nonumber
+ \frac{g}{2L}\sum_{k_1,k_2,k_3,k_4=1} ^M  
{b}^*_{k_1}{b}^*_{k_2}{b}_{k_3}{b}_{k_4}\delta(k_1+k_2-k_3-k_4)  
\end{eqnarray}
(notice that Eq.~(\ref{BH_cl}) implies the normalization condition $\sum_k |b_k(t)|^2=M$) and angular brackets denote the average over the sampling ensemble.  We use the following ensemble of initial conditions,
\begin{equation}\label{initial}
b_k(t=0)=\sqrt{n_k}e^{i\theta_k} \;,
\end{equation}
with $\theta_k$ being random phases. It is easy to see that it correctly reproduces the thermal SPDM of non-interacting bosons.

Using the specified initial conditions, we quench the interaction constant to $g=0.4$ and calculate the kinetic energy $E_{\rm K}$ of the system, which is given by the first term in the BH Hamiltonian, and the potential energy $E_{\rm P}$ of the system, which is given by the second term in the BH Hamiltonian. It is seen in the main panel in Fig.~\ref{fig0} that the system rapidly relaxes to the new stationary state with a slightly higher value of the kinetic energy. Since the kinetic energy per particle is associated with the temperature of the Bose gas, this implies a slightly higher temperature, which one obtains by fitting the diagonal elements of the steady-state SPDM to the Bose-Einstein distribution.  Also, since $E_{\rm K}(t)=\sum_k E_k \rho_{k,k}(t)$,  the rate of energy relaxation is correlated with the relaxation rate of the SPDM to the new steady state, which is given by the thermalization rate $\gamma$. In principle, one can estimate the value of $\gamma$ already from the data presented in Fig.~\ref{fig0}. However, we obtain a more accurate result if we analyze autocorrelation functions of the bath in the steady-state regime. 
\begin{figure}
\centering
\includegraphics[width=8.5cm]{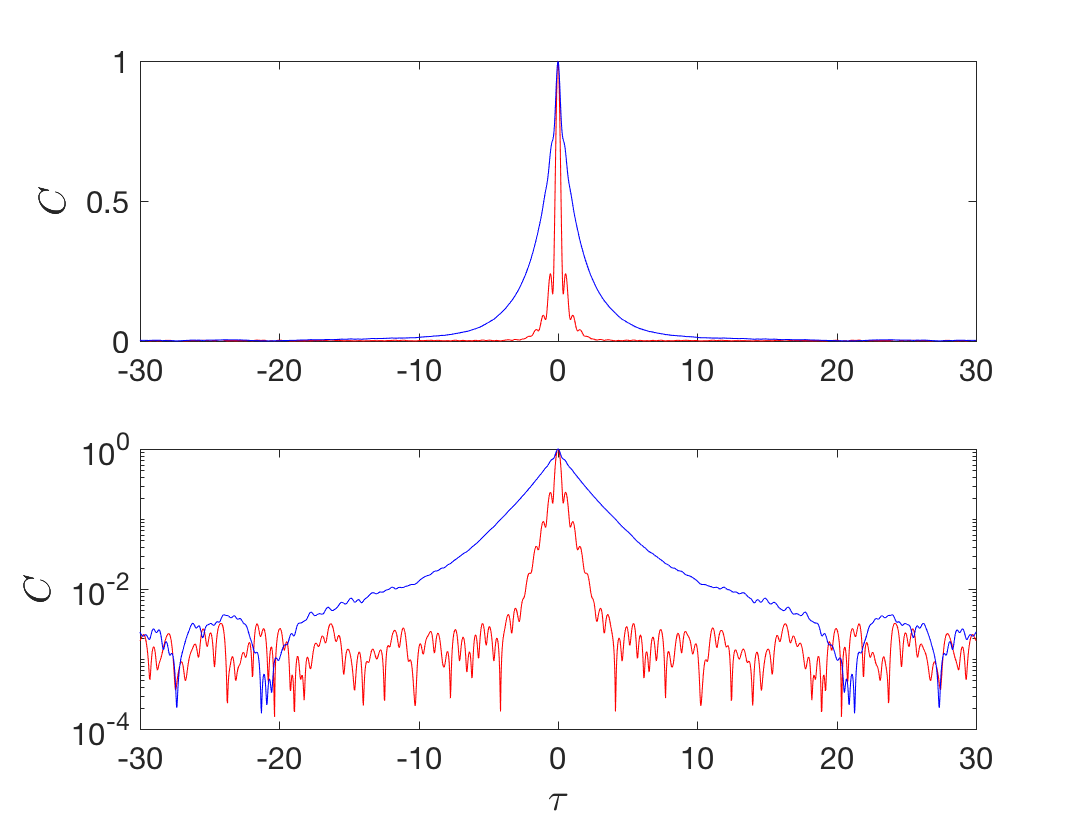}
\caption{Correlation function Eq.~(\ref{corr_cl}) for $\beta=0.2$, red lines, and $\beta=2$, blue lines, in the linear and logarithmic scales.  The system  parameters are $J=1$, $U=0.4$, $\bar{n}=1$ and $M=40$. Average over $10^{11}$ realization of random phases $\theta_k$.}
\label{fig1}
\end{figure}
\begin{figure}[t]
\centering
\includegraphics[width=8.5cm]{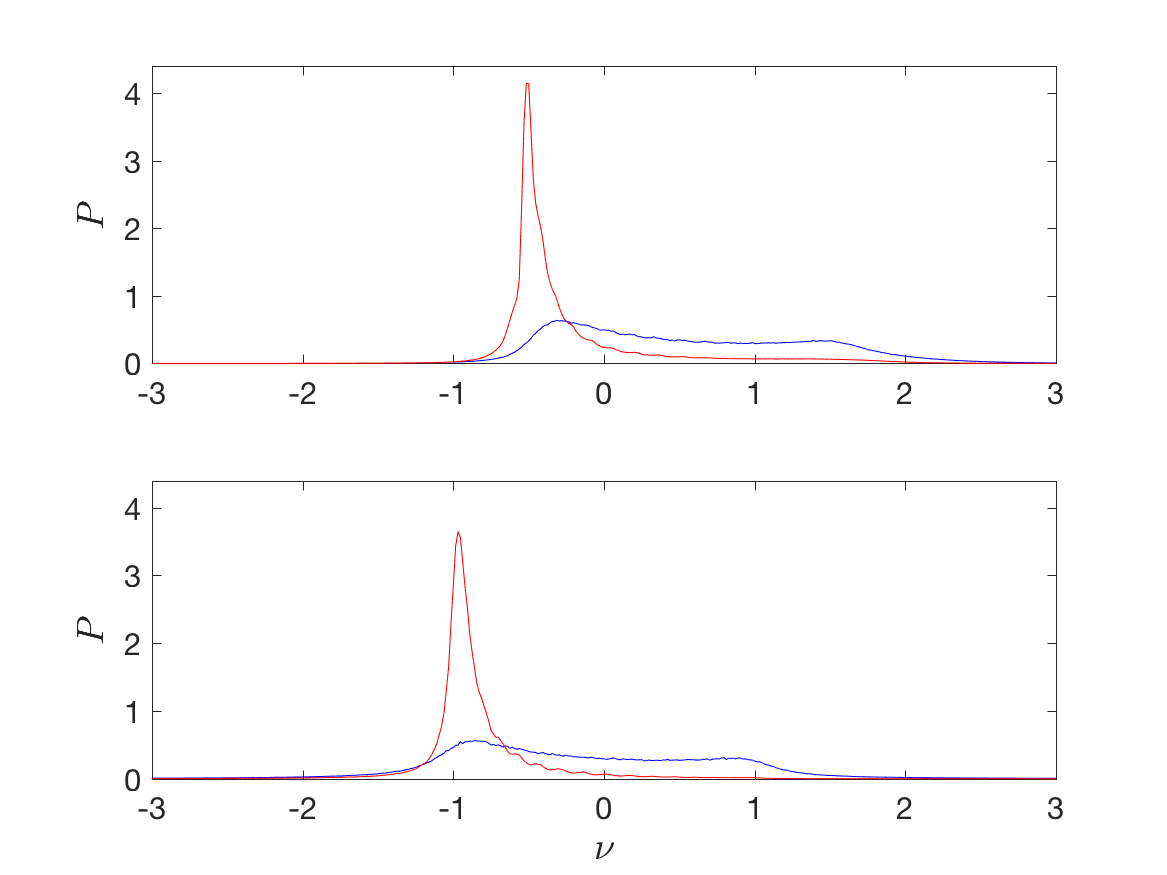}
\caption{The bath spectral density  for $\beta=0.2$, red lines, and $\beta=2$, blue lines. The other parameters are the same as in Fig.~\ref{fig1}, upper panel, and Fig.~\ref{fig2}, lower panel.}
\label{fig3}
\end{figure}

Fig.~\ref{fig1} shows the auto-correlation function Eq.~(\ref{corr_qu})  for $\hat{A}=\hat{a}_\ell$, which in the pseudo-classical approach is given by
\begin{equation}\label{corr_cl}
C(\tau;t)= \langle a^*_\ell(t+\tau) a_\ell(t) \rangle \;,
\end{equation}
and which is independent of $\ell$ due to the translational symmetry of the system. 
It is seen in Fig.~\ref{fig1} that in the high-temperature case $\beta=0.2$ the correlation function decays exponentially, while in the low-temperature case $\beta=2$ there are some deviations from the exponential decay. Yet, even in this case we have the characteristic decay time $\tau_{c}$ for the auto-correlation function. In the next section we shall relate $\tau_{c}$ to the thermalization rate $\gamma$.

Along with the auto-correlation function of the bath, we shall need in what follows the spectral density of the bath, 
\begin{equation}\label{spectral}
P(\nu)=\langle | a_\ell(\nu) |^2 \rangle  \;,  
\end{equation}
where $a_\ell(\nu)$ is the Fourier transform of $a_\ell(t)$. For the parameters of  Fig.~\ref{fig1}, this quantity is depicted in the upper panel of Fig.~\ref{fig3}. As expected, the region of support of $P(\nu)$ is determined by the energy interval  $| E_k| \le J$ for the bath eigenmodes and is shifted to the right by the mean interaction energy.
 

\section{Semi-microscopic bath model}
\label{sec4}

\begin{figure}
\centering
\includegraphics[width=8.5cm]{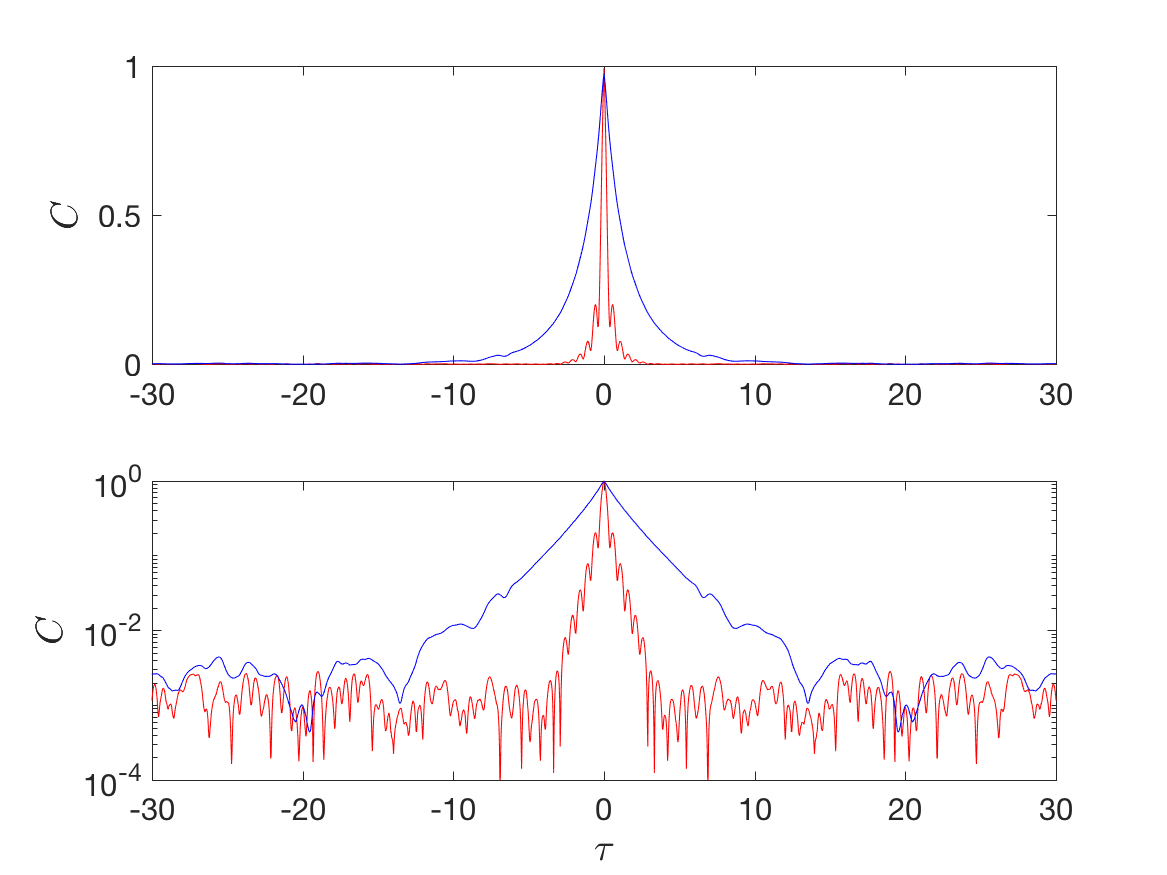}
\caption{Correlation function Eq.~(\ref{corr_cl}) calculated on the basis of the semi-microscopic model for $\beta=0.2$ and $\gamma=0.4$, red lines, and $\beta=2$ and $\gamma=0.12$, blue lines. Average over $10^{11}$ realizations of random phases $\theta_k$ and the stochastic process $\xi(t)$.}
\label{fig2}
\end{figure}

This section discusses the semi-microscopic models of the bath, where the density matrix  $\widehat{\cal R}(t)$ obeys the master equation 
\begin{equation}\label{semi}
\frac{d  \widehat{\cal R}}{d t}=-i[ \widehat{\cal H}_{0}, {\cal R}] -\frac{\gamma}{2} \sum_k{\cal L}_k(\widehat {\cal R}) \;, \\
\end{equation}
(here $\widehat{\cal H}_{0}$ is the BH Hamiltonian for $U=0$). The explicit form  of the Lindblad relaxation operators in Eq.~(\ref{semi}) is 
\begin{eqnarray}\nonumber
{\cal L}_k(\widehat{\cal R})= (\bar{n}_k+1)
\left(\hat{b}_k^{\dagger}\hat{b}_k \widehat{\cal R}-2\hat{b}_k\widehat{\cal R}\hat{b}_k^{\dagger} 
+\widehat{\cal R}\hat{b}_k^{\dagger}\hat{b}_k \right) \\
+ \bar{n}_k \left(\hat{b}_k\hat{b}_k^{\dagger}  \widehat{\cal R}-2\hat{b}_k^{\dagger} \widehat{\cal R}\hat{b}_k 
+ \widehat{\cal R}\hat{b}_k\hat{b}_k^{\dagger} \right)  \;. 
\end{eqnarray}
It is easy to show that this master equation ensures relaxation of the SPDM to the thermal state, and the parameter $\gamma$ is the thermalization rate by construction. It can also be shown that in the pseudo-classical approach Eq.~(\ref{semi}) corresponds to the Fokker-Planck equation with the friction and diffusion terms  \cite{116}, which can be unveiled into the  following Langevin equations,  
\begin{equation}\label{dyn1}
i\dot{b}_k=\left(E_k+i\frac{\gamma}{2}\right) + \sqrt\frac{n_k \gamma}{2}\xi(t) \;,
\end{equation}
where $\xi(t)$ is the Winner process. Thus, the semi-microscopic bath is given by the set $M$  of damped and stochastically driven linear oscillators with eigenfrequencies $E_k$. We calculate the autocorrelation function of this bath and, by adjusting the parameter $\gamma$,  bring it as close as possible to the correlation function of the microscopic bath. Comparing  Fig.~\ref{fig2} with Fig.~\ref{fig1}, we conclude that the semi-microscopic model can indeed mimic the microscopic bath. 
 
\begin{figure}
\centering
\includegraphics[width=8.5cm]{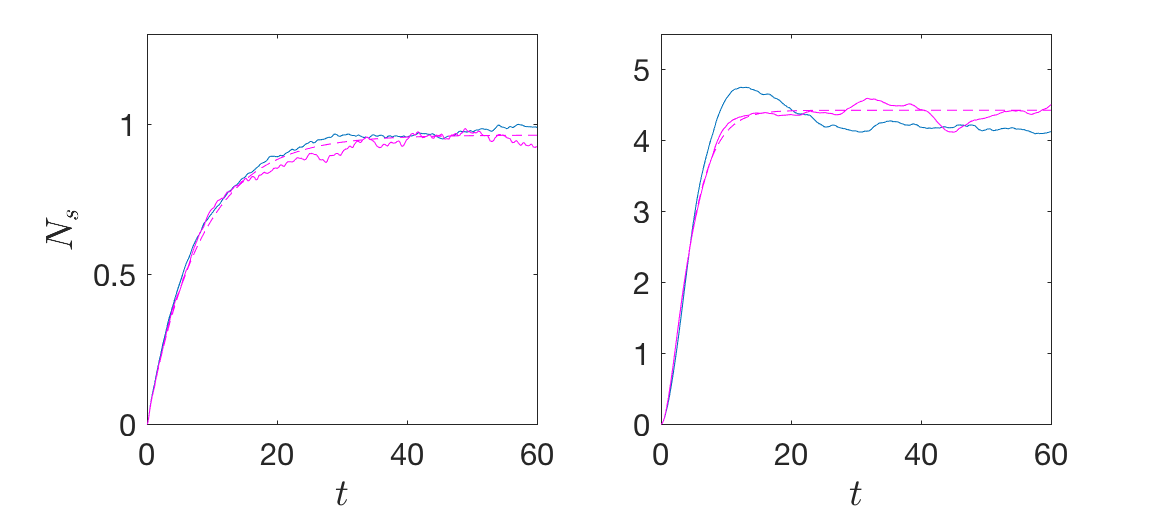}
\caption{The mean number of particles in the probe oscillator as a function of time calculated by using the microscopic model (blue lines) and semi-microscopic model (magenta lines).  The bath parameters are indicated in the captions to Fig.~\ref{fig1} and Fig.~\ref{fig2} for the left and right panels, respectively. The oscillator frequency $\omega$ corresponds to the center of the spectral density if $\beta=0.2$ and the peak of the spectral density if $\beta=2$. The coupling constant is $\epsilon=0.1$.  Additional dashed lines are exact solutions for the semi-microscopic model.}
\label{fig4}
\end{figure}

Let us check the above conclusion by studying the effect of each bath on a probe system. As such, we consider the linear oscillator coupled to an arbitrary site of the BH system via the reduced hopping matrix element $\epsilon\ll J$, 
\begin{equation}\label{non_lin}
\widehat{H}_s= \omega (\hat{c}^\dagger\hat{c}+1/2) +\epsilon(\hat{c}^\dagger\hat{a}_\ell +h.c.) \;.
\end{equation}
We are interested in the population dynamics $N_s(t)={\rm Tr}[ \hat{c}^\dagger\hat{c}\widehat{\cal R}(t)]$. For the semi-microscopic bath, this problem can be solved exactly; see dashed lines in Fig.~\ref{fig4}. The solid magenta lines are the result obtained by using the Langevin equations (\ref{dyn1}), where deviation from the exact result is due to a finite number of realizations. These curves should be compared with the blue lines for the macroscopic bath. Good agreement is observed. 

\section{Conclusion}
\label{sec5}

We analyze the $M$-site semi-microscopic model of the thermal bath of Bose particles in the lattice, which classically is the set of stochastically driven and damped linear oscillators with the frequencies  $E_k=-J\cos(2\pi k/M)$. Assuming the thermodynamic limit $M\rightarrow\infty$, this model was used for studying stationary current of Bose particles across different mesoscopic structures in the two-terminal setup \cite{116,123,134}. For a finite $M$, this model was shown to be the dual system to the fully microscopic model of the bosonic bath given by the BH model, if we adjust the oscillator friction coefficient to the thermalization rate $\gamma$ of the microscopic model. This means, in particular, that both baths have the same spectral densities, the same correlation functions, and the same effect on a small probe system weakly coupled with the bath.

The other assertion may also be true. Namely, in the stationary regime, the BH model, which classically can be viewed as the system of coupled nonlinear oscillators, is the dual system for the set of damped and driven linear oscillators. This allows us to extract the thermalization rate of the BH system (which appeared to depend on the temperature)  by comparing its autocorrelation function and spectral density with those of the semi-microscopic model of the bosonic bath.

Finally, we stress the main difference between the two bath models: the semi-microscopic model is an open system while the microscopic model is a closed system which conserves the total energy and number of particles.  These conservation laws allow us to address the equilibration problem, where the two coupled BH systems relax to the same thermal state \cite{137,preprint}. Clearly, this problem cannot be addressed by using semi-microscopic bosonic baths.

\vspace{0.5cm}


 

\begin{thebibliography}{10}
\bibitem{remark1}
Strictly speaking, Eq.~(\ref{BE}) refers to the case of non-interacting bosons. In what follows, we restrict ourselves to the case of weakly interacting bosons where small deviations of the steady-state SPDM from the Bose-Einstein SPDM can be neglected.
\end{thebibliography}
\end{document}